\documentclass[11pt]{article}

\usepackage[atend]{bookmark}
\bookmarksetup{numbered=true}

\usepackage{orcidlink}
\usepackage{amsmath}%
\usepackage{amssymb}%
\usepackage{graphicx}
\usepackage{xspace}
\usepackage{mathrsfs}  
\usepackage{physics}

\newtheorem{postulate}{Postulate}

\def\({\big(}
\def\){\big)}

\newcommand{\hilbert}{\mathcal{H}}

\newcommand{\oper}[1]{\widehat{\mathbf{#1}}}

\newcommand{\ie}{\textit{i.e.}\ }
\newcommand{\etc}{\textit{etc}}

\newcommand{\xThree}{\boldsymbol{x}}
\newcommand{\pThree}{\boldsymbol{p}}
\newcommand{\q}{\boldsymbol{q}}

\newcommand{\n}{\mathbf{n}}

\begin{document}

\title{And spacetime emerges as already being}
\author{Ovidiu Cristinel Stoica\ \orcidlink{0000-0002-2765-1562}
\thanks{Dept. of Theoretical Physics, NIPNE---HH, Bucharest, Romania. \\
	Email: \href{mailto:cristi.stoica@theory.nipne.ro}{cristi.stoica@theory.nipne.ro},  \href{mailto:holotronix@gmail.com}{holotronix@gmail.com}}}
\date{\today}

\maketitle

\begin{abstract}
Relativistic spacetime has incredible explanatory power and survived all experiments up to date. But when one tries to combine it with quantum theory, internal tensions of quantum theory seem to be amplified in the context of a block universe, \emph{eg.} superpositions involving different spacetime geometries, the wavefunction collapse, and the value-indefiniteness due to quantum contextuality. At the Fifth Spacetime Conference I proposed that the 4D spacetime is post-determined so that all past and future measurements have globally consistent results. This seems controversial since in the temporal picture it appears as requiring a conspiratorial fine tuning of the initial conditions. Apparently unrelated to this, in the previous Minkowski Meeting I presented an underdeterminacy between observables and their physical meanings, showing that to resolve it we have to go beyond pure relations and admit that the nature of the relata privileges certain observables as pertaining to spacetime, and that this nature is also responsible for our sentience. Now I propose that the observer's role entailed by this finding can post-determine the block universe without affecting the past structure, but only the assignment of physical meaning to the observables during observations. This results in a new unitary-evolution-only interpretation of quantum mechanics that doesn't require collapse, many-worlds, extra variables or a conspiratorial fine tuning of the initial conditions. It also entails a new kind of free-will that doesn't break causality or the block universe, being both libertarian and compatibilist. In this new framework, spacetime is still post-determined, but it appears as already being.
\end{abstract}

\begingroup
\renewcommand{\thesection}{Act \Roman{section}}

\section{Contradictory Laws?}
\label{act:cs-over}

The first Act is about the notorious \emph{measurement problem} in Quantum Theory, which calls for resolving the apparent tension between two central Postulates of Quantum Theory.

In the following, the state of the universe is represented by an abstract unit vector $\ket{\psi(t)}$ in a complex vector space $\hilbert$ called the \emph{state space}.

\begin{postulate}[Unitary evolution]
\label{pp:unitary}
 The \emph{evolution law} is given by the Schr\"odinger equation, whose solutions have the form
\begin{equation}
	\label{eq:unitary_evolution}
	\ket{\psi(t)}=\oper{U}(t,t_0)\ket{\psi(t_0)},
\end{equation}
where $\oper{U}(t,t_0):=e^{-i/\hbar(t-t_0)\oper{H}}$ and $\oper{H}$ is the Hamiltonian operator. 
\end{postulate}

An observable quantity $A$ is represented by an operator $\oper{A}$.
Normally, we talk about observables of subsystems, but in this discussion it is more appropriate to consider $\oper{A}$ to be an observable of the entire universe, because a subsystem is represented on a factor space $\hilbert_S$ of $\hilbert$, so $\hilbert=\hilbert_S\otimes\hilbert_E$, where $\hilbert_E$ is the state space of the rest of the universe. Then, an operator $\oper{A}_S$ on $\hilbert_S$ extends to an operator $\oper{A}:=\oper{A}_S\otimes\oper{I}_E$ on the entire state space $\hilbert$, where $\oper{I}_E$  is the identity operator on $\hilbert_E$.

\begin{postulate}[Measurement]
\label{pp:measurement}
When a discrete quantity $A$ is measured, the result of the measurement is an eigenvalue $a$ of the operator $\oper{A}$.
The probability that the result is $a$ is given by the \emph{Born rule}
\begin{equation}
\label{eq:born-rule}
P_a=\bra{\psi}\oper{P}_a\ket{\psi},
\end{equation}
where $\oper{P}_a$ is the projector on the space of eigenvectors with eigenvalue $a$.
The state of the observed system becomes a unit eigenvector $\ket{a}$ of $\oper{A}$, where
\begin{equation}
\label{eq:proj-state}
\ket{a}=\frac{\oper{P}_a\ket{\psi}}{\abs{\oper{P}_a\ket{\psi}}}.
\end{equation}
\end{postulate}

When we say that $\ket{a}$ is an eigenvector and $a$ an eigenvalue of $\oper{A}$ we mean that $\oper{A}\ket{a}=a\ket{a}$.

We can see that there is a contradiction between Postulate~\ref{pp:unitary}, stating that the state changes according to equation~\eqref{eq:unitary_evolution}, and Postulate~\ref{pp:measurement}, stating that the state changes according to equation~\eqref{eq:proj-state}.

One may object that there is a contradiction between Postulates~\ref{pp:unitary} and~\ref{pp:measurement} only if you have the obsession that the universe should always follow the law.
Especially since this law is postulated by us. Then, one may propose that, in fact, the true law is the following:

\begin{quote}
Postulate~\ref{pp:unitary} applies only as long as we don't do measurements, and as soon as we even take a glance at the system, its state collapses, Postulate~\ref{pp:unitary} is abrogated for an instant, and for that instant the interim law becomes Postulate~\ref{pp:measurement}, immediately followed by reinstating Postulate~\ref{pp:unitary}.
\end{quote}

This standard position regarding the measurement problem, besides being artificial, doesn't answer the question ``when exactly should we apply each of these two Postulates?''

For this reason, many prefer other explanations, most of them being focused on eliminating the role of the observer.
One of them is based on the remark that, since $\sum_a \oper{P}_a=\oper{I}$, just before the measurement the state has the form
\begin{equation}
\label{eq:proj-state-wmi}
\ket{\psi}=\sum_a\oper{P}_a\ket{\psi}=\sum_a\abs{\oper{P}_a\ket{\psi}} \ket{a}.
\end{equation}

Then, we can invoke the linearity of the time evolution to propose that the worlds represented by the eigenvectors $\ket{a}$ evolve independently of each other, each of them carrying ``copies'' of everything from the original world $\ket{\psi}$, but differing in the result of the measurement and all consequences following from this difference.
This is the \emph{many-worlds interpretation}~\cite{Everett1973TheTheoryOfTheUniversalWaveFunction}, which replaces Postulate~\ref{pp:measurement} with 
\begin{enumerate}
	\item 
the remark that Postulate~\ref{pp:unitary} is never violated, that it only seems that the projection from equation~\eqref{eq:proj-state} really happened, and in fact the state remains as in equation~\eqref{eq:proj-state-wmi},
and
	\item 
an argument (differing from an author to another) that the Born rule~\eqref{eq:born-rule} follows somehow automatically, despite the fact that equation~\eqref{eq:proj-state-wmi} seems to suggest exactly a world $\ket{a}$ for each possible outcome $a$~\cite{Stoica2023TheRelationWavefunction3DSpaceMWILocalBeablesProbabilities,Stoica2025BornRuleQuantumProbabilityAsClassicalProbability}.
\end{enumerate}

Others are not satisfied with this multiplicity of worlds, or with other parts of the many-worlds interpretation, especially the way the Born rule is derived, and postulate that there are also  classical-like point-particles~\cite{Bohm1952SuggestedInterpretationOfQuantumMechanicsInTermsOfHiddenVariables}, guided by the wavefunction $\psi(\q,t)=\braket{\q}{\psi(t)}$, where
\begin{equation}
\label{eq:q-par}
\q=\(q_1,q_2,\ldots,q_{3n}\)=\(\underbrace{{x}_1,{y}_1,{z}_1}_{\textnormal{particle }1},\underbrace{{x}_2,{y}_2,{z}_2}_{\textnormal{particle }2},\ldots,\underbrace{{x}_n,{y}_n,{z}_n}_{\textnormal{particle }n}\)
\end{equation}
represents the \emph{position configuration}. The \emph{position configuration space} consists of all possible eigenvalues of the position operators
\begin{equation}
\label{eq:q-obs}
\oper{q}:=\(\hat{q}_1,\hat{q}_2,\ldots,\hat{q}_{3n}\)=\(\underbrace{\hat{x}_1,\hat{y}_1,\hat{z}_1}_{\textnormal{particle }1},\underbrace{\hat{x}_2,\hat{y}_2,\hat{z}_2}_{\textnormal{particle }2},\ldots,\underbrace{\hat{x}_n,\hat{y}_n,\hat{z}_n}_{\textnormal{particle }n}\).
\end{equation}

Another solution to the measurement problem is to postulate that there is a particular way in which collapse occurs, and it happens at random times~\cite{GhirardiRiminiWeber1986GRWInterpretation}.
There are other proposals to resolve the measurement problem, but this article cannot do justice by reviewing all these proposals.

I will sketch a solution presented at the Fifth Spacetime Conference~\cite{Stoica2021PostDeterminedBlockUniverse}.
It is based on the idea that somehow Postulate~\ref{pp:measurement} is satisfied without actually violating Postulate~\ref{pp:unitary}, but also without having more worlds.

It is clear that, in extreme situations, Postulate~\ref{pp:measurement} can be satisfied without violating Postulate~\ref{pp:unitary}, if it just happens that already
\begin{equation}
\label{eq:no-collapse}
\ket{\psi}=\ket{a}
\end{equation}
just before the measurement.
To understand how this can be, consider first that we measure the spin of a silver atom along the $z$ axis, when its spin already is along the $z$ axis.
Then, of course, there would be no need to collapse its state.
This is possible, but only if the spin just happens to already be aligned with the $z$ axis, which is very unlikely to happen by accident.
But it can happen, for example if we already measured the spin along the $z$ axis, we prepared the atom's spin to be along the $z$ axis, and if we repeat the measurement, we should obtain the same result without disturbing the atom.

But what if we prepared the atom to have its spin along the $x$ axis?
Then, if the measurement is along the $z$ axis, it may seem that a collapse has to take place.
But even in this case, there are unobservable degrees of freedom, not only in the silver atom, but also in the device making the preparation and the measuring device. These unobservable degrees of freedom affect what happens with the observed atom in all this time.
Recall that what we measure is not in fact the spin $\oper{A}_S=\sum_a a\oper{P}^S_a$ of the silver atom, but the total observable $\oper{A}:=\oper{A}_S\otimes\oper{I}_E=\sum_a a\oper{P}^S_a\otimes\oper{I}_E$. Then, $\oper{A}=\sum_a a\oper{P}_a$, where $\oper{P}_a=\oper{P}^S_a\otimes\oper{I}_E$. More precisely, we only know what the pointer of the measuring device shows us, and this is only that the system is in a state from the eigenspace $\oper{P}_a\hilbert=\oper{P}^S_a\hilbert_S\otimes\hilbert_E$.

Maybe this is the best time to discuss another problem, which is that the world appears to be classical at the macroscopic level, in the sense that there are properties which never appear to be in a superposition.

\begin{postulate}[Macroscopic physical properties]
\label{pp:macro-properties}
There is a set
\begin{equation}
\label{eq:macro-properties}
\mathcal{M}:=\{M_1,M_2,\ldots\}
\end{equation}
of compatible macroscopic physical properties, in principle available for direct observation.
These properties are represented by operators
\begin{equation}
\label{eq:assignment-macro}
M_j \mapsto \oper{M}_j,
\end{equation}
so that, for all $j\neq k$,
\begin{equation}
\label{eq:assignment-macro-commute}
\oper{M}_j\oper{M}_k=\oper{M}_k\oper{M}_j.
\end{equation}
All observable macroscopic states are common eigenstates of these operators.
\end{postulate}

Again, Postulate~\ref{pp:unitary} implies that a state vector $\ket{\psi(t)}$ may become a vector that is not a common eigenvector of the macroscopic operators $\oper{M}_j$, so to satisfy Postulate~\ref{pp:macro-properties}, the system may have to jump into such an eigenstate.
In fact, given that the pointer states from Postulate~\ref{pp:measurement} are macroscopic states, Postulate~\ref{pp:macro-properties} is a generalization of Postulate~\ref{pp:measurement}. We can even extend the Born rule from equation~\eqref{eq:born-rule} to Postulate~\ref{pp:macro-properties}.

So, when we measure a property of a subsystem, we measure in fact a property of the entire universe, and Postulate~\ref{pp:measurement} refers to the state of the entire universe.
When a Silver atom is prepared to have its spin aligned along the $x$ axis, we do not only measure that atom, but the system consisting of the atom and the device used to prepare it, or any other system with which it interacted in the past. To achieve a definite spin along the $z$ axis, the uncontrollable interactions had to conspire somehow to make the spin of the Silver atom reorient along the $z$ axis, even if we thought it was oriented along the $x$ axis.
Understanding this allows enough freedom for the initial conditions of the universe to be such that there is never a real contradiction between Postulate~\ref{pp:unitary} and Postulate~\ref{pp:measurement}.
But, of course, this would imply that they are extremely fine tuned in a conspiratorial way, which may be unacceptable.

As explained in~\cite{Stoica2021PostDeterminedBlockUniverse}, unacceptable as this may seem to some, the alternative may seem unacceptable to others.
It was shown that violations of unitary evolution lead to violations of the conservation laws~\cite{Burgos1993ConservationLawsQM,Stoica2018TheUniverseRemembersNoWavefunctionCollapse,Stoica2021PostDeterminedBlockUniverse}, that it creates even more difficulties for the relation with General Relativity~\cite{Stoica2021PostDeterminedBlockUniverse}, and that the nonlocal alternatives are in conflict with the relativity of simultaneity~\cite{Bell2004SpeakableUnspeakable,Stoica2021PostDeterminedBlockUniverse}.
Ultimately, until experiments will be able to decide among various proposals, it seems we are stuck with relying on our personal preferences.

Note that there are different ways to interpret the fine tuning that seems to be required to reconcile Postulate~\ref{pp:unitary} and Postulate~\ref{pp:measurement}. One of them is to interpret things happening in a temporal order as in the \emph{presentist} picture of spacetime, requiring a conspiratorial fine tuning of the initial conditions, a position ridiculed by Bell as \emph{superdeterminism}~\cite{Bell2004SpeakableLaNouvelleCuisine}. Another way to see this is by allowing parts of the past to be ``unwritten'' yet, as in interpretations based on \emph{retrocausality}~\cite{deBeauregard1977TimeSymmetryEinsteinParadox}, or as in the \emph{global consistency hypothesis} proposed and developed in~\cite{Stoica2008SmoothQuantumMechanics,Stoica2008FlowingWithAFrozenRiver,Stoica2012QMGlobalAndLocalAspectsOfCausalityInQuantumMechanics,Stoica2016QMQuantumMeasurementAndInitialConditions,Stoica2016OnTheWavefunctionCollapse,Stoica2018TheUniverseRemembersNoWavefunctionCollapse,Stoica2021PostDeterminedBlockUniverse}. 
But no matter how you put it, it seems that when we choose the experimental setup, the initial conditions of the universe have to be aligned with our choice.

This possibility can be illustrated by Wheeler's \emph{delayed-choice experiment}~\cite{Wheeler1978ThePastAndTheDelayedChoiceDoubleSlitExperiment}, which he interprets as showing that the observer participates to the very initial conditions of the universe.
In this experiment (see Figure~\ref{fig:delayed-choice}), light is sent through a Mach-Zehnder interferometer.
Light is split into two by a beam splitter, each half-ray is reflected by a mirror so that both halves are brought together, and they are recombined constructively using a second beam splitter. Wheeler's first plot twist is that we send one photon at a time and decide whether to place or not the second beam splitter of the interferometer, the one that recombines the photon's wavefunction, \emph{after} the photon left the first beam splitter. This delayed choice seems to determine whether the photon was fully reflected or fully transmitted, or only half-reflected and half-transmitted by the first beam splitter. But since the decision is made after the photon interacts with the first beam splitter, it seems that this interaction is affected by the future choice.

\begin{figure}[!ht]
\centering
\includegraphics{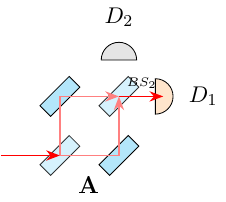}
\includegraphics{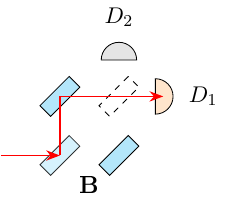}
\includegraphics{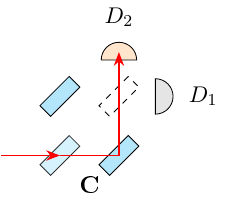}
\caption{\small{\label{fig:delayed-choice}Wheeler's delayed-choice experiment.
If the second beam splitter is present, the photon follows both paths  (\textbf{A}). 
If the second beam splitter is not present, the photon follows either the upper path (\textbf{B}) or the lower path (\textbf{C}). Wheeler's plot twist: the decision whether to use the second beam splitter is made after the photon interacts with the first beam splitter.}}
\end{figure}

Wheeler's second plot twist is to imagine using, instead of the first beam splitter and the mirrors, the gravitational pull of a galaxy. Then, we can experiment with a photon emitted immediately after the Big Bang, which is deflected by the galaxy acting as a gravitational lens, and we can decide whether to use or not the second beam splitter to recombine its two paths now.
Then, the information whether the photon will travel along a path around the galaxy used as a beam splitter, or along two paths so that later our beam splitter can recombine it, should be written in the very initial state of the universe.
Wheeler concludes that, by choosing what to do with the second beam splitter, we can decide the initial conditions of the photon at the Big Bang,
and concludes that the universe is \emph{participatory}, in the sense that observers from within the universe have a word to say about the initial state of the universe!

It is possible, of course, to explain the apparent retrocausality from Wheeler's delayed-choice experiment by the standard view, that in fact a collapse happens about the moment of the measurement, resetting the state so that it only seems that the photon was traveling all the time either along a single path or along both. That is, contrary to appearances, the initial conditions of the universe did not align with the measurement setup, but the present state was replaced with one that would have come from the initial conditions aligned with the experimental setup, as if the past history leading to the moment of the measurement was rewritten.
We can compare this with the young-earth creationist belief that the world was created 6 000 years ago, and the fossils, geological evidence, astronomical evidence, carbon dating, and all other evidence were planted by the evil one to mislead us to believe that it is much older.

However, if resetting the state now to make it seem as if it was aligned with our present choices seems like resetting the history, arranging them ahead of time to align with our future choice would seem conspiratorial. 

But later in this article I will explain that it is possible to solve the measurement problem without fine tuning, superdeterminism, or retrocausality, without collapse, without additional variables, without many-worlds, just a single world evolving unitarily all the time, in which every measurement yields a definite outcome.
This may seem impossible, but in the meantime a new possibility appeared: that the apparent overdetermination of the solutions due to the tension between Postulate~\ref{pp:unitary} and Postulate~\ref{pp:measurement} is compensated by the underdetermination of the relation between operators and the physical properties they represent, explained in~\cite{Stoica2024SentientObserversAndTheOntologyOfSpacetime}.

\section{Emergent Spacetime?}
\label{act:cs-emergent-spacetime}

Most approaches to solve the measurement problem and to explain why the world appears to be classical at the macroscopic level appeal to \emph{decoherence}. Decoherence is a mechanism that aims to explain how a preferred basis emerges, one in which the wavefunction branches irreversibly so that each branch describes a definite outcome of the measurement. 
The preferred basis is also a common eigenbasis of the macroscopic degrees of freedom $\oper{M}_j$ from Postulate~\ref{pp:macro-properties}.
But for the pointer subsystems, we take the reduced density matrix. When decoherence happens, the reduced density matrix becomes diagonal.

Decoherence by itself does not lead to a definite outcome, being just the diagonalization of the reduced density matrix describing the pointer's state. To get a definite outcome of the measurement, it is also required that all diagonal elements vanish, except for the one describing the outcome. In the many-worlds interpretation more diagonal elements remain, but they are oblivious of each other and do not interfere subsequently.
In Bohm's interpretation, they also remain, but only one of them remains relevant in guiding the point-particles. Decoherence was precisely anticipated by Bohm~\cite{Bohm1952SuggestedInterpretationOfQuantumMechanicsInTermsOfHiddenVariables} and Everett~\cite{Everett1957RelativeStateFormulationOfQuantumMechanics}, before being ``officially'' discovered~\cite{JoosZeh1985EmergenceOfClassicalPropertiesThroughInteractionWithTheEnvironment,Zeh1996DecoherenceAndTheAppearanceOfAClassicalWorldInQuantumTheory,Zurek1991DecoherenceAndTheTransitionFromQuantumToClassical,Schlosshauer2007DecoherenceAndTheQuantumToClassicalTransition}. Both Bohm's and Everett's are approaches to the measurement problem that avoid collapse by allowing the wavefunction to branch require decoherence, because if the branches were to interfere again, this would result in the wrong probabilities. But also spontaneous collapse approaches~\cite{GhirardiRiminiWeber1986GRWInterpretation} require decoherence, for the collapse mechanism to select a branch with a definite outcome.

Decoherence should lead to the diagonalization of the reduced density matrix of the pointer states. Among the pointer observables we should include all macroscopically distinguishable observables. But the vast majority of states do not have and do not evolve irreversibly into such a diagonal form. For this to happen, the universe must start in a very special initial state.
This may seem to be ensured~\cite{Wallace2012TheEmergentMultiverseQuantumTheoryEverettInterpretation} by the already known condition that the Second Law of Thermodynamics requires a special, low-entropy initial state~\cite{Boltzmann1964LecturesOnGasTheory}.
But, based on the analysis of the consistency of the records of measurements, the initial conditions have to be much more strongly fine tuned, in a way that also depends on the evolution law~\cite{Stoica2024DoesQuantumMechanicsRequireConspiracy}.

The realization that decoherence is not guaranteed except for special initial conditions may be the reason why it is often believed that the pointer basis, or the pointer observables, emerge dynamically.
That is, they are not predetermined physical properties, but they are selected by the dynamics itself, as those in which the reduced density matrix becomes diagonal irreversibly~\cite{Zurek2003DecoherenceEinselectionAndTheQuantumOriginsOfTheClassical,JoosZeh1985EmergenceOfClassicalPropertiesThroughInteractionWithTheEnvironment}.

The emergence of the preferred basis was just one of the structures postulated to emerge from the quantum structure.
When trying to quantize gravity, space itself is claimed to emerge.
For example, Carroll and Singh propose that this happens due to the requirement that the interactions are local~\cite{CarrollSingh2019MadDogEverettianism,Carroll2021RealityAsAVectorInHilbertSpace}.
This already had a counterpart in non-relativistic Quantum Mechanics~\cite{DavidAlbert1996ElementaryQuantumMetaphysicsInBook}. But for Quantum Gravity, they assume that regions of space have associated their own Hilbert spaces (as it happens in general in Quantum Field Theory), and, motivated by the entropy bound, that the dimension of this Hilbert space is finite for finite-size regions. They rely on a previous result regarding the factorization of the state space so that the Hamiltonian describes local interactions. It was claimed that such a factorization, when it exists, it is unique~\cite{CotlerEtAl2019LocalityFromSpectrum}. In fact, what was shown in~\cite{CotlerEtAl2019LocalityFromSpectrum} is not that it is unique, but that, in almost all cases, if such a factorization exists, all others are unitarily equivalent to it (that is, there are no ``duals'').

But none of these structures emerge uniquely~\cite{Stoica2022SpaceThePreferredBasisCannotUniquelyEmergeFromTheQuantumStructure,Stoica2023NoGoResultsOnEmergentSpaceAndOtherStructures,Stoica2023PrinceAndPauperQuantumParadoxHilbertSpaceFundamentalism,Stoica2024DoesTheHamiltonianDetermineTheTPSAndThe3dSpace}.
From the Hamiltonian and the observables as abstract operators alone, if any of these structures emerges, infinitely many other instances of them, with physically different implications, also emerge.
They are unitarily equivalent, but physically distinct, leading to infinitely many families of worlds that appear to have different physical properties.
These structures include space or spacetime, a preferred basis, whether it is a global basis or a pointer basis, a preferred decomposition into subsystems (the \emph{tensor product structure} of the state space~\cite{Stoica2024DoesTheHamiltonianDetermineTheTPSAndThe3dSpace,Stoica2022SpaceThePreferredBasisCannotUniquelyEmergeFromTheQuantumStructure}), classicality, and in general, any structure expected to make a physically observable difference.

The reason behind this enormous ambiguity is the very large symmetry of the state space, which contains infinitely many families of unitary transformations that preserve the Hamiltonian but change these structures into isomorphic structures that result in physically different observations.
For example, different space-structures result in completely different arrangements of matter in space, which in general cannot even be related by isometries of space.

Therefore, given that all these structures appear to be physically unique, despite being isomorphic, something has to break this symmetry, but what? If what breaks the symmetry would be another, unobservable structure, this would increase the number of degrees of freedom, and therefore the ambiguity would increase even more. In addition, how are structures that cannot be observed in principle supposed to lead to observable structures?
This is the reason why, when we normally introduce Quantum Mechanics, we specify which operators are position observables, which are momentum observables, \etc. That is, it is not enough that operators have certain spectra and are in certain relations with one another, their physical meaning should be known beforehand, it does not simply emerge from these relations.

\section{Operators \emph{vs.} Physical Meaning?}
\label{act:cs-under}

Modern physics seems to rely solely on what can be observed, on finding relations between observables, and based on these relations, decoding structures.

This gives the impression that all we need is the state space $\hilbert$, the Hamiltonian operator $\oper{H}$, which gives the evolution equation~\eqref{eq:unitary_evolution}, and the state vector $\ket{\psi(t_0)}$.
All our observations are, then, the result of applying operators to $\ket{\psi}$ to extract the values of the physical properties, and from these, to decode structures like space, subsystems, \etc.
As seen in~\ref{act:cs-over}, this turns out to be insufficient, explaining why standard presentations provide as well the tensor product structure $\hilbert\cong\hilbert_1\otimes\hilbert_2\otimes\ldots$, the position operators as in equation~\eqref{eq:q-obs}, the canonically conjugate momentum operators \etc.

But if the relations, if the structure alone would be sufficient, we should be able to decode from the structure alone what operators are position operators, what operators are momentum operators
\begin{equation}
\label{eq:p-obs}
\oper{p}:=\(\hat{p}_1,\hat{p}_2,\ldots,\hat{p}_{3n}\)
\end{equation}
and so on.
After all, all we can observe in experiments are relations, and all we can describe in theories are mathematical structures consisting of relations~\cite{ChangAndKeisler1990ModelTheory,Hodges1997ShorterModelTheory,Gratzer2008UniversalAlgebra}.
This is why structural realism is the default philosophical position in physics. This may not be said explicitly, but it is common in physics to accept that two apparently different descriptions of a physical system are equivalent, provided that we can translate from one description into the other so that each element of one of the descriptions has a unique correspondent in the other one.

This would mean that we should be able to extract the physical meaning of the operators from the structure alone, but this is impossible.
A simple example is the following. Consider the non-relativistic quantum Hamiltonian
\begin{equation}
\label{eq:schrod_hamiltonian_NRQM}
\oper{H} = \sum_{j=1}^\n\frac{1}{2m_j}\hat{\pThree}_{j}^2
+ \mathop{\sum_{j=1}^\n\sum_{k=1}^\n}_{j\neq k}\hat{V}_{j,k}\(\abs{\hat{\xThree}_j-\hat{\xThree}_k}\),
\end{equation}
where 
$m_j$ is the mass of the particle $j$, $\hat{\xThree}_{j}=\(\hat{x}_{j1},\hat{x}_{j2},\hat{x}_{j3}\)$ are the position and 
$\hat{\pThree}_{j}=\(\hat{p}_{j1},\hat{p}_{j2},\hat{p}_{j3}\)$
 are the momentum operators for the particle $j$, $\hat{\pThree}_{j}^2=\hat{p}_{j1}^2+\hat{p}_{j2}^2+\hat{p}_{j3}^2$, and the potential $\hat{V}_{j,k}$ depends only on the absolute value of the differences of the positions,
\begin{equation}
\label{eq:delta-x}
\abs{\hat{\xThree}_j-\hat{\xThree}_k}=\sqrt{\(\hat{x}_{j1}-\hat{x}_{k1}\)^2+\(\hat{x}_{j2}-\hat{x}_{k2}\)^2+\(\hat{x}_{j3}-\hat{x}_{k3}\)^2}.
\end{equation}

It is easy to see that any unitary transformation $\oper{S}$ that commutes with $\oper{H}$ will find other position and momentum operators 
$\hat{\xThree}'_{j}=\(\hat{x}'_{j1},\hat{x}'_{j2},\hat{x}'_{j3}\):=\(\oper{S}\hat{x}_{j1}\oper{S}^\dagger,\oper{S}\hat{x}_{j2}\oper{S}^\dagger,\oper{S}\hat{x}_{j3}\oper{S}^\dagger\)$, $\hat{\pThree}'_{j}=\(\hat{p}'_{j1},\hat{p}'_{j2},\hat{p}'_{j3}\):=\(\oper{S}\hat{p}_{j1}\oper{S}^\dagger,\oper{S}\hat{p}_{j2}\oper{S}^\dagger,\oper{S}\hat{p}_{j3}\oper{S}^\dagger\)$.
These new operators are in the exact same relation to each other, and $\oper{H}$ has the same form~\eqref{eq:schrod_hamiltonian_NRQM} when expressed in terms of these operators.
But the wavefunction $\psi\(\xThree_1,\xThree_2,\ldots,t\):=\braket{\xThree_1,\xThree_2,\ldots}{\psi(t)}$ will depend, of course, of this choice, since in general $\braket{\xThree_1,\xThree_2,\ldots}{\psi(t)}\neq\braket{\xThree_1',\xThree_2',\ldots}{\psi(t)}$, where $\ket{\xThree_1,\xThree_2,\ldots}$ are the common eigenvectors of the operators $\(\hat{\xThree}_1,\hat{\xThree}_2,\ldots\)$, and $\ket{\xThree_1',\xThree_2',\ldots}$ are the common eigenvectors of the operators $\(\hat{\xThree}_1',\hat{\xThree}_2',\ldots\)$.
Note that I am not talking about expressing equation~\eqref{eq:schrod_hamiltonian_NRQM} in a different basis, but about finding other operators $\hat{\xThree}'_{j}$ and $\hat{\pThree}'_{j}$ that are in the same relation with each other and with $\oper{H}$ as $\hat{\xThree}_{j}$ and $\hat{\pThree}_{j}$ are.

This simple example illustrates a more general observation: whatever operators we would consider in our quantum theory to represent the relevant physical properties, it is impossible to recover the physical meaning, their quality such as of positions, momentum, \etc, solely from relations, from structure.
To find the physical meaning, we have to go beyond structure.

But modern physics, structural realism, physicalism, all say one thing: that the stuff in itself does not matter, only its structure matters. That no physical explanation should appeal to the nature of that stuff, because its nature does not transpire in the experiments, which can only give us relations. That a world in which the stuff is replaced with another kind of stuff will be physically identical, as long as the structure is the same and changes in time in the same way.

And, according to physicalism, this should apply to consciousness too: two different worlds with the same structure should contain beings with identical sentient experiences~\cite{KirkSquires1974ZombiesVMaterialists,sep-zombies,Dennett1993ConsciousnessExplained,Carroll2021ConsciousnessAndTheLawsOfPhysics}.

So how can the physical meaning of the operators emerge within structural realism and physicalism?
Maybe if we include the observer's structure? After all, we, the observers, establish what operator represents the position and what operator represents the momentum. But let us see if including the observer's structure is sufficient to make physical meaning emerge.

\section{Why Can We Know?}
\label{act:cs-knowledge}

Let us now see if we can find out how observers assign physical meanings to the operators.
We will try to see if they do this by virtue of their structure alone, by relational means, without invoking anything beyond physicalism.
In the following, by \emph{observer-like structure} we will understand only the structure of an observer, or any other structure isomorphic to that of an observer. This may seem strange, one may ask ``why not call it simply `observer'?''. The reason for this choice is that it will turn out that not all isomorphic observer-like structures can really be observers.
I will just summarize the proof, for more details, please refer to~\cite{Stoica2024SentientObserversAndTheOntologyOfSpacetime}, as well as~\cite{Stoica2023AreObserversReducibleToStructures,Stoica2023AskingPhysicsAboutPhysicalismZombiesAndConsciousness,Stoica2025StructuralRealismAndTheUnderdeterminationOfThePhysicalMeaning,Stoica2025WhatMakesYouAnObserver}.

The idea of the proof is quite natural, once \ref{act:cs-under} is understood: consider a world in which an observer knows the value of a physical property of an external object.
This is a very general situation, since each of us knows something about something else.

Based on what we have seen in \ref{act:cs-under}, a unitary transformation $\oper{S}$ reassigns the physical meanings of the operators.
The unitary group acts transitively on the state space, in the sense that any unit vector $\ket{\psi(t)}$ is mapped into any other unit $\ket{\psi'(t)}$ vector by some unitary transformation $\oper{S}$ (there are infinitely many such transformations), that is, $\ket{\psi(t)}=\oper{S}\ket{\psi'(t)}$.
We use this observation, not to change the state vector, but to map the position operators $\oper{q}=\(\hat{q}_1,\hat{q}_2,\ldots,\hat{q}_{3n}\)$ into another possible choice of position operators $\oper{q}'=\(\hat{q}'_1,\hat{q}'_2,\ldots,\hat{q}'_{3n}\)$, where $\hat{q}_j'=\oper{S}\hat{q}_j\oper{S}^\dagger$. Let us denote the eigenvalues of the new position-like operators by $\q_j'$, and their common eigenvectors by $\ket{q_1',\ldots,q_j',\ldots}=\oper{S}\ket{q_1,\ldots,q_j,\ldots}$. They satisfy $\hat{q}'_j\ket{q_1',\ldots,q_j',\ldots}=q_j'\ket{q_1',\ldots,q_j',\ldots}$.
Then, the wavefunction $\psi(\q,t)=\braket{\q}{\psi(t)}$ will appear, in the basis of position eigenvectors $\(\ket{q_j'}\)_j$, as the wavefunction $\psi'(\q,t)=\braket{\q}{\psi'(t)}$. This happens because $\psi'(\q,t)=\braket{\q}{\psi'(t)}=\bra{\q}\(\oper{S}^\dagger\ket{\psi(t)}\)
=\(\bra{\q}\oper{S}^\dagger\)\ket{\psi(t)}=\braket{\q'}{\psi(t)}$.
Since $\ket{\psi'(t)}$ was arbitrary, it follows that any wavefunction will look, for a suitable choice of the position-like operators, like any other wavefunction!
In other words, the world's state is so ambiguously encoded in the structure alone, that it is not distinguishable from any other possible state of the world!

Applying this to our observer-like structure encoding in its brain the value of a property of the external world, the idea that structure is sufficient implies that the same state exhibits identical observer-like structures, encoding the same value of the external property, but for which the actual external object has completely different values for that property.
The correlation between the data about the property encoded in the observer-like structure's brain and the actual value of that property is zero.
In other words, structural realism and materialism imply that observers know nothing about anything.
But, I dare to say, we have direct empirical evidence that we know many things about the external world.

A possible reaction to this simple proof may be that we should only allow transformations that do not change the form of the dynamical law, that is, we need to impose that the transformation $\oper{S}$ preserves the Hamiltonian operator $\oper{H}$, that they commute. But this does not change the correlation from zero, because it was shown in~\cite{Stoica2023PrinceAndPauperQuantumParadoxHilbertSpaceFundamentalism} that even under this constraint there will be other bases in which the wavefunction appears as containing the external object in states for which the property under consideration has another value.

If all isomorphic observer-like structures would be sentient, almost all of them would have encoded in their brains the wrong values of the properties of external objects. This goes against everything we know about the world. It follows that something other than the structure, including the observer's structure, is responsible for the correspondence between operators and the physical properties they represent.
More importantly, it follows that only some observer-like structures can be sentient, while most of them, even if they are isomorphic with the structure of a sentient observer, are insentient. They are philosophical zombies. If they all were sentient, we could be any one of them, purely randomly, and so we would know nothing about anything.
This refutes structural realism and materialism, and it shows that sentience is fundamental, since it plays the necessary role of anchoring the structures in physical meaning. More details can be found in~\cite{Stoica2024SentientObserversAndTheOntologyOfSpacetime} and references therein.

Note that I cannot say what this sentience is, if one asks for a definition in terms of structure and behavior only. This is exactly the conclusion of the proof. All I can say is that sentience is associated with some structure but not with most of them, for reasons that are beyond structure, and this is needed not just to explain the fact that we have experiences and we are not zombies, but also to explain why physics works and even why we can know anything about the external world.

\section{Freedom \emph{vs.} Law?}
\label{act:cs-freedom}

Now that we have seen that sentience is unavoidable as a fundamental principle in physics, let us recall a related question, that of \emph{free-will}.
Later it will turn out that they are in fact strongly related.

Since physical laws exist, it may seem that our choices do not belong to us, but that they are just happenings in a world of which we are just subsystems, and we identify with these happening and claim authorship.
This is believed by many to be the case if the natural laws are deterministic. But indeterminism does not seem to restore our freedom either, since being a leaf blown by a random wind does not make our choices free. 

By contrast, it may be argued that at least determinism allows us to finish the actions we start to perform, while indeterminism seems to leave permanently room for unpredictable actions that turn us away from our goals. For example, in this very moment I type these words, and I do my best to determine the outcome. If randomness would interfere too much with my actions, this would lead to errors that I cannot prevent or control.

Determinism may suggest that we are controlled, but it also offers us control. And, in a deeper sense, it offers to our selves a continuity, we act as we are, and how we are is based on how we were a moment ago, we do not simply jump through time from a different personality with some intentions to another personality with different intentions. And when we change, it is because the change was already in us. Even if the change is triggered from the outside, it is our response. This makes, at least for some, the case that our freedom is guaranteed by our ability to continue to be the same and to act the same, and change in a way determined by our own past, and not by randomness. Perhaps this may be the best case for \emph{compatibilism}, the thesis that free-will is compatible with determinism.

And even if relativistic spacetime, known to philosophers as the \emph{block universe}, with its eternalist picture of humans as four-dimensional beings frozen in this tapestry in which simultaneity itself is relative, may make free-will seem even more of a non-sense, acting according to your past will remain valid, and so a compatibilist would find no issue with this.

On the other hand, a causal loophole that allows randomness would not necessarily lead to the sabotage of our actions, and it is seen by some as the only chance for novelty, growth, evolution. The idea that freedom requires the possibility to break with the past every once in a while is the reason for the proposal called \emph{libertarian free-will}.
Not as uncontrolled randomness, but rather as defined by Chisholm~\cite{Chisholm1964HumanFreedomAndTheSelf}:

\begin{quote}
If we are responsible, and if what I have been trying to say is true, then we have a prerogative which some would attribute only to God: each of us, when we act, is a prime mover unmoved. In doing what we do, we cause certain events to happen, and nothing---or no one---causes us to cause those events to happen.
\end{quote}

The apparent indeterminism entering physics with Quantum Mechanics gave hope for this freedom.
And the fact that quantum measurements can produce novelty is implied by the Kochen-Specker theorem~\cite{KochenSpecker1967HiddenVariables}, which shows that values that cannot be determined by the past arise.

So which option would give us more freedom?
Maybe both? Fortunately, it is possible to have the best of both worlds, to be determined by your own past, but also to be able to determine the hidden parts of your past so that, when examined causally, they seem to have determined your present choices.

Recall the proposal from~\ref{act:cs-over}: determinism is consistent with the apparent wavefunction collapse, which is only apparent, and given this, the choice of the measurements implies that we have a word to say about the yet-to-be observed degrees of freedom from the very initial conditions.
And this seems to allow a sort of libertarian free-will which is compatible with determinism, a determinism in which unmanifest degrees of freedom become manifest~\cite{Stoica2008ConvergenceAndFreeWill,Stoica2008FlowingWithAFrozenRiver,Stoica2024FreedomInTheManyWorldsInterpretation}.
We will return to this to see if there is a place for it, if it is needed, or even if it makes sense.

\section{Who Says ``I Am''?}
\label{act:cs-self}

A common argument supporting the reductionism of consciousness to matter is that, if consciousness were something fundamental, it would still be unable to have effects on the world, because the world is causally closed.
On the other hand, we have seen in \ref{act:cs-knowledge} that the stuff whose structure we study in Physics is sentiential. Physical properties are grounded in sentience. Our knowledge of these properties is grounded in the sentiential stuff that we normally call matter, but which is not phenomenally inert, as it should be if materialism were true.

At first sight, there is no conflict with the causal closure, because sentience is not an external ingredient; from \ref{act:cs-knowledge} it follows that the very stuff that makes everything is itself sentiential in nature.
What we observe as structure is the structure of this sentiential stuff, and its changes are taking place in it.
Then, there seems to be no conflict between consciousness and the causal closure of the physical world.

However, there is a problem.
We now have two sources that testify for the existence of sentience. The first, the old one, is that we know we are sentient. We have sentient experiences, we feel, we experience qualia. One may imagine that we only say that we are sentient, that it was perhaps evolutionary advantageous to convince others that we are sentient beings, and to convince ourselves, maybe this made us take better care of ourselves and of each other. So maybe it is just a lie we like to believe. But now we have another source, a mathematical proof based on physics, and not on subjective experience.

But even if sentience is within the substrate of everything, or even if it is the substrate of everything, this does not mean that a rock is sentient.
Here is an example: you can conceive of a rock in your mind, you may dream it, but this does not make it sentient.
A rock is not sentient, a clock is not sentient, but is a robot sentient?
What about a robot that claims to be sentient?
Maybe the robot was just programmed to say it is sentient, but maybe it has no sentient experience.
Similarly, maybe we are programmed by evolution to believe that we are sentient, and we are not.
\ref{act:cs-knowledge} proved otherwise, but it does not explain why our claim that we are sentient comes from the fact that we are sentient.

Let me explain this using Searle's Chinese Room~\cite{Searle1980ChineseRoom}, but with a different purpose than the original argument. Imagine a human who does not know Chinese at all, but who uses some sorts of dictionaries to exchange messages with other people, in Chinese. But the dictionaries are not of the usual kinds, they do not translate in and from that human's language. They are just some combinatorial rules that, when followed strictly, even blindly, work as a computer program, as an AI able to speak Chinese. Suppose further that the computer program, while behaving like an AI, is definitely just programmed to appear to understand what is doing, but it does not understand anything, it is just a plain program, maybe even a lookup table. So the human does not need to understand what it does, from her point of view she just follows some rules blindly. Yet, she exchanges messages in Chinese as if she understands them.
Question: does the fact that she is sentient automatically transfers to the Chinese-speaking AI that she simulates?
Does that AI borrow sentience from her?
If so, would that AI be sentient even if it was implemented by some clockwork mechanism instead of a human being? 

Similarly, even if we are made of ``pure consciousness'', whatever this may mean, this does not necessarily ensure that we are even slightly sentient. Or consider a dream character acting as if it is sentient. There is no guarantee that it borrows even a shade of the dreamer's sentience. But it may claim to be sentient, and it may plead very convincingly, in our dream, that it suffers or it is happy.

Then, the question posed here is the following:
\begin{quote}
Why do we say we're sentient? Is it \emph{because} we are, or because our structure carries a program that says so?
\end{quote}

According to materialism, we may say we are sentient because the structure utters the words saying this, the brain patterns correspond to what we would expect the patterns of thinking this would be, and maybe this is all there is about being sentient.
But we have seen that if the physical properties and their knowledge were not grounded in sentience, there would be no knowledge of the physical properties. But 
\begin{quote}
For a correspondence between knowledge and external properties to be grounded in sentience, not only the properties have to be grounded in sentience. For this, our knowledge has to be grounded in sentience too.
\end{quote}
The reason we say we are sentient must come somehow from this connection.

\section{Observation \emph{vs.} Creation?}
\label{act:cs-physication}

Maybe our decisions come from the automatic functioning of our brains. Indeed, most of them are automatic, accumulating many repeated previous choices, many of them automatic too. But somehow something led us to trust the fact that we have sentient experiences. Could this be \emph{because} we do have sentient experiences? A possibility, the most plausible in my opinion, is that the fact that sentience is responsible for both
\begin{enumerate}
	\item 
the existence of physical qualities that distinguish otherwise isomorphic structures and for our knowledge of these qualities (as seen in \ref{act:cs-knowledge}),
	\item 
and for the reason why we say we are sentient.
\end{enumerate}

We say it because we mean it.

\begin{quote}
If we say that we are sentient \emph{because} we are, it follows that sentience has causal effects in the world.
\end{quote}

Quantum Mechanics leaves this option available, by allowing unknown degrees of freedom to stay hidden until we do quantum measurements, when they surface.
Quantum measurements allow microscopic differences, which are not directly observable, to be amplified when they are observed.
And, as seen in~\ref{act:cs-over}, this may be possible even without breaking the determinism of unitary evolution, but it has a strong flavor of backward causality.

But now, with~\ref{act:cs-under} and~\ref{act:cs-knowledge}, a new possibility occurs, which alows the state vector evolving as in equation~\eqref{eq:unitary_evolution} to be unconstrained by future measurements, removing the apparent need for retrocausality.
Recall from Postulate~\ref{pp:measurement} that, when we measure a quantity $A$, the result of the measurement is an eigenvalue $a$ of the operator $\oper{A}$, and the state vector $\ket{\psi}$ appears to become an eigenvector $\ket{a}$ of $\oper{A}$.
This is normally understood as happening because the state vector jumps into an eigenvector of the operator $\oper{A}$, an operator assumed to be known beforehand.
But if the relation between physical properties and the operators representing them is selected by sentience, as we have seen in~\ref{act:cs-under} and~\ref{act:cs-knowledge}, this opens the possibility that the state vector is not affected, but rather the choice of the operator $\oper{A}$ corresponding to the physical property $A$ happens due to the observation.
Postulate~\ref{pp:measurement} can be understood not as forcing the state vector $\ket{\psi}$ to become an eigenvector $\ket{a}$ of a preexisting $\oper{A}$, but as deciding the operator $\oper{A}$ representing the physical property $A$ to be such that the state vector $\ket{\psi}$ is an eigenvector $\ket{a}$ of the newly selected $\oper{A}$.

To understand this, it is important to emphasize that $\ket{\psi(t)}$ is just a unit vector, not the wavefunction. All unit vectors are the same, because for any two unit vectors there are unitary transformations transforming one of them into the other. Only the existence of operators with special meaning distinguishes two unit vectors. One of them is the Hamiltonian, but we have seen that this is insufficient. The wavefunction $\psi(\q,t)=\braket{\q}{\psi(t)}$ is not just the unit vector, it is obtained from the unit vector $\ket{\psi(t)}$, representing the state, by projecting it on the position eigenspaces.

If the position operators themselves are not assigned to begin with, but their assignment takes place gradually in time, as new positions are observed, this freedom can be used to reconcile Postulates~\ref{pp:unitary} and~\ref{pp:measurement} without collapse and without a conspiratorial fine tuning.

Let us see how this works. We start with the macroscopic operators $\oper{M}_1,\oper{M}_2,\ldots$ from Postulate~\ref{pp:macro-properties}. They determine a decomposition of the state space $\hilbert$ as
\begin{equation}
\label{eq:macrostates-decomposition}
\hilbert=\bigoplus_{a\in\mathscr{A}}\hilbert_a,
\end{equation}
where $\mathscr{A}$ is a set of labels of the subspaces, and each subspace $\hilbert_a$ consists of vectors for which each of the operators $\oper{M}_j$ has the same eigenvalue.
The subspaces $\hilbert_a$ from \eqref{eq:macrostates-decomposition} represent the \emph{macrostates}. Different macrostates are distinguished by some macroscopic properties. Each subspace $\hilbert_a$ determines a \emph{macroprojector}, \ie a projection operator $\oper{P}_a$ so that
\begin{equation}
\label{eq:macrostates}
\hilbert_a=\oper{P}_a\hilbert.
\end{equation}

The initial state $\ket{\psi_0}$ of the universe at the Big Bang had to be special, with very small entropy.
We assume that it belonged to an initial macrostate $\hilbert_0$,
\begin{equation}
\label{eq:state-init}
\ket{\psi_0}\in\hilbert_0.
\end{equation}

Since the entropy of the state represented by $\ket{\psi(t)}$ increases in time, for distinct times $t_2> t_1>t_0$, the vectors from the subspace $\oper{U}(t_2,t_0)\hilbert_0$ represent states of higher entropy than those from the subspace $\oper{U}(t_1,t_0)\hilbert_0$, so they can be distinguished macroscopically.
Then, for any $t\geq t_0$, there is a decomposition
\begin{equation}
\label{eq:evol-macro-decomposition}
\oper{U}(t,t_0)\hilbert_0=\bigoplus_{a\in\mathscr{A}(t)}\hilbert_a,
\end{equation}
where $\mathscr{A}(t)\subset\mathscr{A}$.
In particular, from equation~\eqref{eq:state-init}, $\mathscr{A}(t_0)=\{0\}$.

Since for different times the entropy is different,
\begin{equation}
\label{eq:evol-macro-distinct}
\oper{U}(t_1,t_0)\hilbert_0\perp\oper{U}(t_2,t_0)\hilbert_0.
\end{equation}

Therefore, for any $t_1\neq t_2$ greater than $t_0$,
\begin{equation}
\label{eq:evol-macro-distinct-labels}
\mathscr{A}(t_1)\cap\mathscr{A}(t_2)=\varnothing.
\end{equation}

This implies that there is always freedom to refine the macroscopic operators so that $\ket{\psi(t)}$ belongs, for any $t\geq t_0$, to a single macrostate $\hilbert_{a(t)}$.
Let us make this a new Postulate:
\begin{postulate}[Assignment]
\label{pp:assignment}
Whenever $\ket{\psi(t)}$ leaves the already assigned macrostates, the new ones are assigned so that $\ket{\psi(t)}$ is in a definite macrostate,
\begin{equation}
\label{eq:assignment-psi}
\ket{\psi(t)}\in\hilbert_{a(t)}.
\end{equation}
\end{postulate}

This resolves the tension between Postulates~\ref{pp:unitary} and~\ref{pp:measurement}. Moreover, whatever measurement settings will exist in the future, they do not need to constrain $\ket{\psi(t_0)}$, because we exploit the freedom to assign operators to the physical properties.
We call this process of assignment \emph{physication}.

One of the key insights of Bohm and Bell was that observations reduce ultimately to observations of positions.
The pointer state may be a hand indicating a number written in a particular place on a dial, or a dot on a photographic plate, or a bubble in a bubble chamber, or the position of some pixels on the display showing the result of the measurement.
Therefore, ultimately, we assign position operators.
Or, if this feels too tributary to non-relativistic Quantum Mechanics, the region of space corresponding to a local algebra of operators.
In all cases, since positions emerge, space itself emerges gradually, with each new measurement, so that previous observations are not contradicted.
And spacetime emerges as already being.

\addcontentsline{toc}{section}{\refname}
\bibliographystyle{plain}
\bibliography{references}

@article{Stoica2008SmoothQuantumMechanics,
  author={O.C. Stoica},
  title={Smooth Quantum Mechanics},
  journal={PhilSci Archive},
  year={2008},
	note = {\href{http://philsci-archive.pitt.edu/archive/00004344/}{philsci-archive:00004344}},
}

@article{Stoica2008ConvergenceAndFreeWill,
  author={O.C. Stoica},
  title={Convergence and Free-Will},
  journal={PhilSci Archive},
	note = {\href{http://philsci-archive.pitt.edu/archive/00004356/}{philsci-archive:00004356/}},
  year={2008}
}

@article{Stoica2008FlowingWithAFrozenRiver,
  author={O.C. Stoica},
  title={Flowing with a Frozen River. {E}ssay awarded with a mention},
  journal={Foundational Questions Institute, \href{http://fqxi.org/community/essay/winners/2008.1}{``The Nature of Time'' essay contest}},
  year={2008},
	note = {\href{http://fqxi.org/community/forum/topic/322}{http://fqxi.org/community/forum/topic/322}, last accessed \today},
}

@article{Stoica2016QMQuantumMeasurementAndInitialConditions,
  title={Quantum measurement and initial conditions},
  author={O.C. Stoica},
	journal={Int. J. Theor. Phys.},
  volume={55},
  number={3},
  pages={1897--1911},
  year={2016},
  publisher={Springer},
	address={Berlin, Heidelberg},
	doi={10.1007/s10773-015-2829-2},
}

@INPROCEEDINGS{Stoica2012QMGlobalAndLocalAspectsOfCausalityInQuantumMechanics,
  author={O.C. Stoica},
	title = {\href{http://dx.doi.org/10.1051/epjconf/20135801017}{Global and local aspects of causality in quantum mechanics}},
	url= "http://dx.doi.org/10.1051/epjconf/20135801017",
	year = 2013,
	month = {9},
	volume = 58,
	pages = "01017",
	booktitle={\href{http://www.epj-conferences.org/index.php?option=com_toc&url=/articles/epjconf/abs/2013/19/contents/contents.html}{EPJ Web of Conferences}, TM 2012 -- The Time Machine Factory [unspeakable, speakable] on Time Travel in Turin},
}

@article{Stoica2016OnTheWavefunctionCollapse,
  author={O.C. Stoica},
	title = {On the Wavefunction Collapse},
  journal={Quanta},
  volume={5},
  number={1},
	pages = {19--33},
	year = {2016},
	note = {\href{http://dx.doi.org/10.12743/quanta.v5i1.40}{http://dx.doi.org/10.12743/quanta.v5i1.40}},
}

@article{Stoica2018TheUniverseRemembersNoWavefunctionCollapse,
  title={The universe remembers no wavefunction collapse},
  author={O.C. Stoica},
  journal={Quantum Stud. Math. Found.},
  volume={5},
  number={4},
  pages={519--533},
  year={2018},
  publisher={Springer}
}

@article{Stoica2021PostDeterminedBlockUniverse,
  author={O.C. Stoica},
  title={The post-determined block universe},
  journal={Quantum Stud. Math. Found.},
	volume={8},
	number={1},
	page={69--101},
  note={\href{http://arxiv.org/abs/1903.07078}{arXiv:1903.07078}},
	archivePrefix = {arXiv},
	primaryClass = {quant-ph},
	year = 2021,
}

@article{Stoica2022SpaceThePreferredBasisCannotUniquelyEmergeFromTheQuantumStructure,
  author={O.C. Stoica},
  title={3D-Space and the preferred basis cannot uniquely emerge from the quantum structure},
  journal={Adv. Theor. Math. Phys.},
  volume={26},
  number={10},
  pages={3895---3962},
  year={2022},
  publisher={International Press of Boston},
	archivePrefix = "arXiv",
	note = {\href{http://arxiv.org/abs/2102.08620}{arXiv:2102.08620}},
}

@article{Stoica2024DoesQuantumMechanicsRequireConspiracy,
  author={O.C. Stoica},
  title={Does quantum mechanics require ``conspiracy''?},
	note={\href{https://arxiv.org/abs/2209.13275}{arXiv:2209.13275}},
  journal={Entropy},
  volume={26},
  number={5},
  pages={411},
  year={2024},
  publisher={MDPI}
}

@article{Stoica2023TheRelationWavefunction3DSpaceMWILocalBeablesProbabilities,
  author={O.C. Stoica},
title = {The Relation between Wavefunction and {3D} Space Implies Many Worlds with Local Beables and Probabilities},
journal = {Quantum Reports},
volume = {5},
year = {2023},
number = {1},
pages = {102--115},
url = {https://www.mdpi.com/2624-960X/5/1/8},
}

@article{Stoica2023AreObserversReducibleToStructures,
  author={O.C. Stoica},
  title={Are observers reducible to structures?},
  year={2023},
	archivePrefix = "arXiv",
	eprint={2307.06783},
	journal={Preprint \href{https://arxiv.org/abs/2307.06783}{arXiv:2307.06783}},
}

@article{Stoica2023AskingPhysicsAboutPhysicalismZombiesAndConsciousness,
  author={O.C. Stoica},
  title={Asking physics about physicalism, zombies, and consciousness},
  journal={PhilSci Archive},
	note={Preprint \href{http://philsci-archive.pitt.edu/23108/}{philsci-archive:23108}},
  year={2023},
	archivePrefix = "philsci",
}

@article{Stoica2023PrinceAndPauperQuantumParadoxHilbertSpaceFundamentalism,
  author={O.C. Stoica},
  title={The prince and the pauper. {A} quantum paradox of {H}ilbert-space fundamentalism},
	eprint={2310.15090},
  year={2023},
	archivePrefix = "arXiv",
	journal={Preprint \href{http://arxiv.org/abs/2310.15090}{arXiv:2310.15090}},
}

@article{Stoica2023NoGoResultsOnEmergentSpaceAndOtherStructures,
  title={No-go results on emergent space and other structures},
  author={O.C. Stoica},
  journal={Journal of Physics: Conference Series},
  volume={2533},
  number={1},
  pages={012027},
  year={2023},
  organization={IOP Publishing},
  url={https://iopscience.iop.org/article/10.1088/1742-6596/2533/1/012027},
}

@article{Stoica2024DoesTheHamiltonianDetermineTheTPSAndThe3dSpace,
  author={O.C. Stoica},
  title={Does the {H}amiltonian determine the tensor product structure and the 3d space?},
	eprint={2401.01793},
  year={2024},
	archivePrefix = "arXiv",
	journal={Preprint \href{http://arxiv.org/abs/2401.01793}{arXiv:2401.01793}},
}

@inproceedings{Stoica2024SentientObserversAndTheOntologyOfSpacetime,
  title={Sentient observers and the ontology of spacetime},
  author={O.C. Stoica},
  booktitle={The {T}hird {H}ermann {M}inkowski {M}eeting on the {F}oundations of {S}pacetime {P}hysics},
	crossref={LingPiubello2024ThirdHermannMinkowskiMeetingOnTheFoundationsOfSpacetimePhysics},
  pages={163--176},
	year={2024},
	archivePrefix = "arXiv",
	eprint={2407.02421},
}

@proceedings{LingPiubello2024ThirdHermannMinkowskiMeetingOnTheFoundationsOfSpacetimePhysics,
  title={The {T}hird {H}ermann {M}inkowski {M}eeting on the {F}oundations of {S}pacetime {P}hysics},
	editor={E. Ling and A. Piubello},
	publisher = {Minkowski Institute Press},
	address={Montreal},
	year =      {2024},
}

@article{Stoica2024FreedomInTheManyWorldsInterpretation,
  title={Freedom in the many-worlds interpretation},
  author={O.C. Stoica},
  journal={Found. Phys.},
  volume={54},
  number={5},
  pages={68},
  year={2024},
  publisher={Springer}
}

@article{Stoica2025StructuralRealismAndTheUnderdeterminationOfThePhysicalMeaning,
  title={Structural Realism and the underdetermination of the physical meaning},
  author={O.C. Stoica},
  journal={J. Phys.: Conf. Ser.},
  volume={2948},
  number={1},
  pages={012014},
  year={2025},
  organization={IOP Publishing}
}

@article{Stoica2025BornRuleQuantumProbabilityAsClassicalProbability,
  author={O.C. Stoica},
  title={Born rule: quantum probability as classical probability},
  journal={Int. J. Theor. Phys.},
  volume={64},
  number={117},
  year={2025},
}

@article{Stoica2025WhatMakesYouAnObserver,
  title={What makes you an observer?},
  author={O.C. Stoica},
  journal={J. Phys.: Conf. Ser.},
	volume = {3017},
	number = {1},
	pages = {012038},
  year={2025},
	month = {jun},
	doi={10.1088/1742-6596/3017/1/012038},
  organization={IOP Publishing},
}

@article{Bohm1952SuggestedInterpretationOfQuantumMechanicsInTermsOfHiddenVariables,
  author={D. Bohm},
  title={{A} suggested interpretation of quantum mechanics in terms of ``hidden'' variables, {I \& II}},
  journal={Phys. Rev.},
  volume={85},
  number={2},
  pages={166--193},
  year={1952},
  publisher={APS}
}

@article{Everett1957RelativeStateFormulationOfQuantumMechanics,
  title={``{R}elative State'' Formulation of Quantum Mechanics},
  author={H. Everett},
  journal={Rev. Mod. Phys.},
  volume={29},
  number={3},
  pages={454--462},
  numpages={8},
  year={1957},
  month={Jul},
  doi={10.1103/RevModPhys.29.454},
  publisher={A.P.S.}
}

@INPROCEEDINGS{Everett1973TheTheoryOfTheUniversalWaveFunction,
  author={H. Everett},
  title={{The Theory of the Universal Wave Function}},
  booktitle={{The Many-Worlds Hypothesis of Quantum Mechanics}},
  year={1973},
  pages={3--137},
	publisher={Princeton University Press},
	address={Princeton, NJ},
}

@article{GhirardiRiminiWeber1986GRWInterpretation,
  author={G.C. Ghirardi and A. Rimini and T. Weber},
  title={Unified Dynamics of Microscopic and Macroscopic Systems},
  journal={Phys. Rev. D},
  year={1986},
  volume={34},
  number={2},
  pages={470--491}
}

@book{Schlosshauer2007DecoherenceAndTheQuantumToClassicalTransition,
	author = {M. Schlosshauer, M.},
	title = {Decoherence and the Quantum-To-Classical Transition},
	year = {2007},
	publisher = {Springer},
	address={Berlin},
}

@article{Zurek1991DecoherenceAndTheTransitionFromQuantumToClassical,
  title={Decoherence and the transition from quantum to classical},
  author={W.H. Zurek},
  journal={Physics Today},
  pages={37},
  year={1991}
}

@article{Zurek2003DecoherenceEinselectionAndTheQuantumOriginsOfTheClassical,
  author={W.H. Zurek},
  title={{Decoherence, Einselection, and the Quantum Origins of the Classical}},
  journal={Rev.\ Mod.\ Phys.},
  year={2002},
  volume={75},
  pages={715},
  note = {\href{http://arxiv.org/abs/quant-ph/0105127}{arXiv:quant-ph/0105127}},
}

@INPROCEEDINGS{Zeh1996DecoherenceAndTheAppearanceOfAClassicalWorldInQuantumTheory,
  author={H.D. Zeh},
  title={{Basic Concepts and Their Interpretation}},
  booktitle={{Decoherence and the appearance of a classical world in quantum theory}},
  editor={Giulini, D. and Joos, E. and Kiefer, C. and Kupsch, J. and Stamatescu, I.O. and Zeh, HD},
  volume={1},
  year={1996},
	publisher={Springer},
}

@article{JoosZeh1985EmergenceOfClassicalPropertiesThroughInteractionWithTheEnvironment,
  title={The emergence of classical properties through interaction with the environment},
  author={Joos, E. and Zeh, H.D.},
  journal={Zeitschrift f{\"u}r Physik B Condensed Matter},
  volume={59},
  number={2},
  pages={223--243},
  year={1985},
  publisher={Springer}
}

@article{KochenSpecker1967HiddenVariables,
  title={The problem of hidden variables in quantum mechanics},
  author={Kochen, S. and Specker, E.P.},
  journal={J. Math. Mech.},
  volume={17},
  pages={59--87},
  year={1967}
}

@article{deBeauregard1977TimeSymmetryEinsteinParadox,
  title={Time symmetry and the {E}instein paradox},
  author={de Beauregard, O.C.},
  journal={Il Nuovo Cimento B (1971-1996)},
  volume={42},
  number={1},
  pages={41--64},
  year={1977},
  publisher={Springer}
}

@book{Dennett1993ConsciousnessExplained,
  title={Consciousness explained},
  author={Daniel Dennett},
  year={1993},
 	publisher={Penguin},
	address={London, U.K.},
}

@article{Burgos1993ConservationLawsQM,
  title={Contradiction between conservation laws and orthodox quantum mechanics},
  author={Burgos, M.E.},
  journal={Journal of Modern Physics},
  volume={1},
  number={2},
  pages={137},
  year={2010},
  publisher={Scientific Research Publishing}
}

@book{Bell2004SpeakableUnspeakable,
  title={Speakable and unspeakable in quantum mechanics: {C}ollected papers on quantum philosophy},
  author={J.S. Bell},
  year={2004},
  publisher={Cambridge Univ. Press},
	address={Cambridge, UK}
}

@incollection{Bell2004SpeakableLaNouvelleCuisine,
  author={J.S. Bell},
  title={La nouvelle cuisine},
  booktitle={Speakable and Unspeakable in Quantum Mechanics},
  publisher={Cambridge Univ. Press},
	address={Cambridge, UK},
  year={2004},
  pages={232--248}
}

@inbook{DavidAlbert1996ElementaryQuantumMetaphysicsInBook,
  title={Bohmian mechanics and quantum theory: {A}n appraisal (Editors J.T. Cushing, A. Fine, and S. Goldstein)},
  author={D.Z. Albert},
  editor={JT Cushing and A Fine and S Goldstein},
  pages={277--284},
	chapter={Elementary quantum metaphysics},
  year={1996},
  publisher={Springer},
	address={Berlin/Heidelberg, Germany}
}

@book{Wallace2012TheEmergentMultiverseQuantumTheoryEverettInterpretation,
  title={The emergent multiverse: {Q}uantum theory according to the {E}verett interpretation},
  author={D. Wallace},
  year={2012},
	publisher={Oxford University Press},
	address={Oxford, UK},
}

@book{Gratzer2008UniversalAlgebra,
  title={Universal algebra},
  author={G. Gr{\"a}tzer},
  year={2008},
  publisher={Springer Science \& Business Media}
}

@book{ChangAndKeisler1990ModelTheory,
  title={Model theory},
  author={C.C. Chang and H.J. Keisler},
  year={1990},
  publisher={Elsevier}
}

@article{Searle1980ChineseRoom,
  title={Minds, brains, and programs},
  author={Searle, J.R.},
  journal={Behavioral and brain sciences},
  volume={3},
  number={3},
  pages={417--424},
  year={1980},
  publisher={Cambridge Univ. Press},
	address={Cambridge, UK}
}

@article{KirkSquires1974ZombiesVMaterialists,
  title={Zombies v. materialists},
  author={Kirk, R. and Squires, R.},
  journal={Proc. Aristot. Soc., Supplementary Volumes},
  volume={48},
  pages={135--163},
  year={1974},
  publisher={JSTOR}
}

@InCollection{sep-zombies,
	author       =	{Kirk, Robert},
	title        =	{{Zombies}},
	booktitle    =	{The {Stanford} Encyclopedia of Philosophy},
	editor       =	{Edward N. Zalta and Uri Nodelman},
	howpublished =	{\url{https://plato.stanford.edu/archives/fall2023/entries/zombies/}},
	year         =	{2023},
	edition      =	{{F}all 2023},
	publisher    =	{Metaphysics Research Lab, Stanford University},
	address={Stanford, California}
}

@article{Carroll2021ConsciousnessAndTheLawsOfPhysics,
  title={Consciousness and the Laws of Physics},
	author={S.M. Carroll},
  journal={Journal of Consciousness Studies},
  volume={28},
  number={9-10},
  pages={16--31},
  year={2021},
  publisher={Imprint Academic}
}

@book{Hodges1997ShorterModelTheory,
   title =     {A shorter model theory},
   author =    {W. Hodges},
   publisher={Cambridge Univ. Press},
	 address={Cambridge, UK},
   isbn =      {0-521-58713-1,9780521587136},
   year =      {1997},
   series =    {},
   edition =   {1},
   volume =    {}
}

@article{CotlerEtAl2019LocalityFromSpectrum,
  title={Locality from the Spectrum},
  author={J.S. Cotler and G.R. Penington and D.H. Ranard},
  journal={Comm. Math. Phys.},
  volume={368},
  number={3},
  pages={1267--1296},
  year={2019},
  publisher={Springer}
}

@inproceedings{CarrollSingh2019MadDogEverettianism,
	title={Mad-dog {E}verettianism: {Q}uantum {M}echanics at its most minimal},
	author={S.M. Carroll and A. Singh},
  booktitle={What is Fundamental?},
	editor={A. Aguirre and B. Foster and Z. Merali},
	publisher={Springer},
	crossref={FQXi2019WhatIsFundamental},
	pages={95--104}
}

@proceedings{FQXi2019WhatIsFundamental,
	title={What is Fundamental?},
	booktitle={What is Fundamental?},
	editor={A. Aguirre and B. Foster and Z. Merali},
	year={2019},
	publisher={Springer}
}

@inproceedings{Carroll2021RealityAsAVectorInHilbertSpace,
	author={S.M. Carroll},
	title={Reality as a Vector in {H}ilbert Space},
  booktitle={Quantum mechanics and fundamentality},
  editor={Valia Allori},
  crossref={Allori2022QuantumMechanicsAndFundamentality},
  pages={211--224},
  year={2022},
  publisher={Springer Nature}
}

@proceedings{Allori2022QuantumMechanicsAndFundamentality,
  title={Quantum mechanics and fundamentality: {N}aturalizing quantum theory between scientific realism and ontological indeterminacy},
  editor={Valia Allori},
  volume={460},
  year={2022},
  publisher={Springer Nature}
}

@book{Boltzmann1964LecturesOnGasTheory,
  title={Lectures on gas theory},
  author={L. Boltzmann},
  year={1964},
  publisher={University of California Press,},
	address={Berkeley}
}

@inproceedings{Wheeler1978ThePastAndTheDelayedChoiceDoubleSlitExperiment,
  title={The "past" and the "delayed-choice" double-slit experiment},
  author={J.A. Wheeler},
  booktitle={Mathematical foundations of quantum theory},
	crossref={Marlow1978MathematicalFoundationsOfQuantumTheory},
  pages={9--48},
  year={1978},
  publisher={Elsevier}
}

@proceedings{Marlow1978MathematicalFoundationsOfQuantumTheory,
  title={Mathematical foundations of quantum theory},
  editor={A.R. Marlow},
  year={1978},
  publisher={Elsevier}
}

@inproceedings{Chisholm1964HumanFreedomAndTheSelf,
  title={Human freedom and the self, {L}indley {L}ecture 1964},
  author={Roderick Chisholm},
	crossref={Kane2001FreeWill},
  booktitle={Free Will},
  pages={47--58},
  year={1964},
}

@proceedings{Kane2001FreeWill,
  title={Free Will},
	editor={Robert Kane},
  year={2001},
  publisher={Wiley-Blackwell},
	address={Oxford, UK},
}

\end{document}